\ifdefined\XeTeXversion\RequirePackage[T1]{fontenc}\fi
\documentclass[conference]{IEEEtran}
\usepackage{cite,amsmath,amssymb,graphicx,booktabs}
\usepackage[hidelinks]{hyperref}
\newcommand{\PaperTitle}{Auditing Acceptance-Curve Transfer for MTP Serving Under a Joint Latency Objective}
\newcommand{\CameraReadyAuthor}{You Liu}
\author{\IEEEauthorblockN{\CameraReadyAuthor}
\IEEEauthorblockA{\textit{Independent Researcher}\\
Bellevue, United States}}

\hypersetup{pdfauthor={\CameraReadyAuthor},pdftitle={\PaperTitle},pdfsubject={},pdfkeywords={}}
\newcommand{\NativeTableRows}{
8 & 2.18 & 3.76 & 1.57 & 0.06 & 0.45 & 0.37\\
16 & 4.02 & 6.50 & 2.49 & 0.10 & 0.74 & 0.57\\
24 & 5.57 & 8.29 & 2.72 & 0.08 & 0.93 & 0.71\\
}

\newcommand{\SloTableRows}{
20 & 0 & 0 & 0 & 0 & 74 & 85 & 0\\
25 & 27 & 27 & 0 & 0 & 41 & 43 & 0\\
\textbf{30} & \textbf{90} & \textbf{90} & \textbf{0} & \textbf{7} & \textbf{29} & \textbf{32} & \textbf{0}\\
35 & 156 & 105 & 4 & 6 & 18 & 19 & 51\\
40 & 205 & 111 & 6 & 6 & 18 & 18 & 94\\
50 & 294 & 123 & 5 & 6 & 12 & 12 & 171\\
60 & 384 & 135 & 5 & 6 & 0 & 0 & 249\\
}

\newcommand{\IntakeRows}{
Native OFF & 512/234.4 & 512/127.4 & 512/92.0\\
Native ON & 511.7/136.2 & 512/78.7 & 511.7/61.8\\
Sim.\ OFF & 512/237.8 & 512/129.2 & 512/93.6\\
C96 code ON & 512/196.3 & 512/108.9 & 511.3/79.9\\
C96 chat ON & 512/203.1 & 512/112.9 & 511.3/82.8\\
Common code ON & 512/105.4 & 512/58.4 & 512/42.9\\
Common chat ON & 512/109.0 & 512/60.6 & 512/44.4\\
}
\newcommand{\FailureRows}{
Native OFF & 0 & 0 & 1536 & 0\\
Native ON & 1170 & 0 & 366 & 0\\
Sim.\ OFF & 0 & 0 & 1536 & 0\\
C96 code ON & 4 & 0 & 1532 & 0\\
C96 chat ON & 0 & 0 & 1536 & 0\\
Common code ON & 1536 & 0 & 0 & 0\\
Common chat ON & 1536 & 0 & 0 & 0\\
}

\begin{document}
\title{Auditing Acceptance-Curve Transfer\\for MTP Serving Under a Joint Latency Objective}

\maketitle

{\footnotesize
\noindent\textbf{Accepted author manuscript.} Accepted at AI\textsuperscript{3}T 2026.\par
\noindent{\normalsize\copyright}\ 2026 IEEE. Personal use of this material is permitted. Permission from IEEE must be obtained for all other uses, in any current or future media, including reprinting/republishing this material for advertising or promotional purposes, creating new collective works, for resale or redistribution to servers or lists, or reuse of any copyrighted component of this work in other works.\par
}
\vspace{0.6\baselineskip}

\begin{abstract}
We compare the choice and predicted benefit of enabling multi-token prediction (MTP) on a Qwen3.8-27B chat replay using acceptance curves measured on code and chat. Goodput counts requests meeting both latency limits per second of cohort intake. At 1.5 seconds to the first token and a mean of 30 ms per subsequent token, both curves and an always-ON rule matched the native winner in all nine paired runs across 8, 16, and 24 clients. Both curves underestimated every native gain with an ON timing adjustment calibrated at 96 clients and overestimated every gain with the OFF-based scale shared by both arms. In a retrospective 20-ms rescore at 24 clients, the adjusted chat forecast tied OFF in all three pairs despite native gains above six requests/s. At 30 ms, both curves favored ON in all 90 blocks with positive OFF goodput. The full simulated grid had zero strict disagreements: 135 blocks ran both ON curves, and 249 had zero OFF goodput, which precludes a strict disagreement. With C96-adjusted timing at 40 ms, six directly compared blocks disagreed and 94 newly positive OFF blocks lacked ON runs. With the same timing model, ending the scoring window at cohort completion gave seven disagreements at 30 ms. The results separate the winning action, the predicted gain, and sensitivity to the scoring definition.

\end{abstract}


\section{Introduction}
An operator enabling multi-token prediction (MTP) needs both the winning setting and its goodput gain. Speculative verification accepts a draft prefix, displacing ordinary decoding~\cite{leviathan}. LLMServingSim takes an acceptance probability for each draft position~\cite{llmsim,specdocs}. Would a code curve in place of a chat curve change a serving choice on chat?

EcoHash measured chat token-throughput ratios of 1.72, 1.54 and 1.43 for MTP at 8, 16 and 24 clients on the model and GPU type used here~\cite{ecohash}. At 96 clients, OFF had higher throughput and ON reduced p95 time per token. Joint per-request latency limits give a different decision measure.

We freeze two forecasts before paired hardware runs and compare their goodput gains. In the broader simulation grid we ask when swapping the curves puts their predicted ON gains on opposite sides of zero. The primary timing model yields six disagreements at a looser per-token limit, all from blocks with zero OFF goodput at the original limit.

\section{Workload and Decision Measures}
\subsection{Qualifying requests per second}
For request \(i\), let \(F_i\) be time from submission to the first token (TTFT) and \(P_i\) the elapsed time from first to last token divided by the number of tokens after the first (TPOT). A one-token response has \(P_i=0\). For a cohort of \(N\) measured arrivals we use
\begin{equation}
 G=\frac{\sum_{i=1}^{N}\mathbf{1}\{F_i\le f,\;P_i\le p\}}{T}.
 \label{eq:goodput}
\end{equation}
Our primary thresholds are \(f=1.5\) s and \(p=30\) ms/token. We take the limits from EcoHash's percentile-based service tier and apply them jointly per request, as in vLLM's request-goodput scoring~\cite{ecohash,vllmbench}.

At concurrency \(C\), each freed client immediately submits the next request. We warm up with \(2C\) arrivals, measure a fixed cohort and keep issuing filler requests until that cohort finishes. Our prespecified \(T\) is its \emph{intake time}, from the first measured dispatch to the first filler dispatch. At \(C=1\) the last measured completion ends intake. Each arm has its own \(T\). Outcomes can become known after intake closes.

For simulator curve \(d\), let \(\widehat{\Delta}_d=\widehat{G}_{\mathrm{on},d}-\widehat{G}_{\mathrm{off}}\). A positive margin favors ON, a negative margin favors OFF, and zero is a tie. A \emph{strict curve disagreement} at a fixed SLO requires \(\widehat{\Delta}_{\rm code}\widehat{\Delta}_{\rm chat}<0\). Nonnegative goodput makes positive OFF goodput necessary. One curve can still tie a zero baseline while the other favors ON.

\subsection{Paired workload and frozen timing models}
EcoHash reports marginal probabilities that a verification step accepts at least one, two or three draft tokens. At depth three these are \((.736,.516,.362)\) for code and \((.733,.475,.313)\) for chat~\cite{ecohash}, a difference of 0.093 expected accepted tokens per unconstrained step. We use LLMServingSim's prefix sampler. Within a timing model, comparing ON curves changes only these probabilities. All arms share request identities and order within each block, and both ON runs share a random seed.

We replay 20 first-turn writing and humanities prompts from MT-Bench~\cite{mtbench}. A previous 96-client OFF run supplies the input/output lengths for 512 requests. Inputs range from 64 to 148 tokens and outputs from 111 to 150. The discovery cohort has \(\max(48,2C)\) measured arrivals per arm. The three order seeds are 4109, 6029 and 9001. Their paired acceptance seeds are 42, 47017 and 88069. Each lower-load native run and its forecast use all 512 identities in block order. Hardware generation can end naturally.

LLMServingSim revision \texttt{4c7f0ad} supplies a BF16 vLLM 0.28.0 RTX PRO 6000 component profile. We use a sequence cap of 128 and batch-token budget of 8,192. Length replay disables prefix caching. Native runs recorded zero cache hits. Fourteen checks replaying realized arrivals through the stock scheduler reproduced the per-request timings~\cite{llmsim,specdocs}.

We evaluate raw timings and two FP8-informed rescalings. The \emph{common} scale \(s(C)\) is the ratio of EcoHash's FP8 chat OFF p95 TPOT to the simulated OFF p95 of the first discovery block. We interpolate the archive linearly between measured loads and also check log-concurrency interpolation. The \emph{C96-adjusted} model uses \(s(C)\) for OFF and \(s(C)\rho\) for every ON arm. We fixed \(\rho=1.8634\) from one native C96 pair, using the ON native-to-simulated p95 TPOT ratio divided by its OFF counterpart. The C96 ON simulation used the acceptance measured in that pair. These scalar corrections multiply TTFT, TPOT and the scoring window, preserving event order. The C96-adjusted model was designated for the primary hardware comparison.

\section{Hardware Choice and Gain Error}
We selected 8, 16 and 24 clients (C8, C16 and C24) for positive simulated OFF goodput and published OFF timing anchors. Before those runs we froze 27 simulated windows, their input hashes and timing factors. The holdout adds new device measurements at these selected loads and reuses discovery prompts, historical lengths and archived OFF timing.

We ran vLLM 0.27.1 with Qwen3.8-27B-FP8 revision \texttt{c3a462c}, BF16 compute and tensor parallelism one on one 96 GB RTX PRO 6000 Blackwell Server Edition. The 18 windows contributed 9,216 scored requests. Six fresh engine sessions formed three pairs, ordered OFF--ON, ON--OFF, and OFF--ON. The load order within each pair rotated through (8,16,24), (16,24,8), and (24,8,16). Both arms received identical prompts and sampling seeds with temperature 0.5 and a 150-token cap. The client timestamped streamed tokens, counted every token in multi-token events, and checked counts against final usage.

\begin{table}[t]
\caption{Held-out native goodput and forecast gains (requests/s). Columns give three-block means. \(R\) is the larger of the two within-arm ranges. Forecasts use C96-adjusted timing.}
\label{tab:native}\centering\footnotesize
\begin{tabular}{@{}rrrrrrr@{}}
\toprule
 & \multicolumn{4}{c}{Native vLLM} & \multicolumn{2}{c}{Forecast gain}\\
\cmidrule(lr){2-5}\cmidrule(l){6-7}
\(C\) & OFF & ON & Gain & \(R\) & Code & Chat\\\midrule
\NativeTableRows
\bottomrule\end{tabular}
\end{table}

\begin{table}[t]
\caption{Qualifying count \(Q\) and intake duration \(T\) (s) at 1.5 s TTFT and 30 ms TPOT. Each cell is mean \(Q\) / mean \(T\) over three blocks of 512 requests. Simulated OFF is shared by both timing models.}
\label{tab:intake}\centering\footnotesize
\begin{tabular}{@{}lrrr@{}}
\toprule
Arm & C8 & C16 & C24\\\midrule
\IntakeRows
\bottomrule\end{tabular}
\end{table}

\begin{figure}[t]\centering
\includegraphics[width=.88\columnwidth]{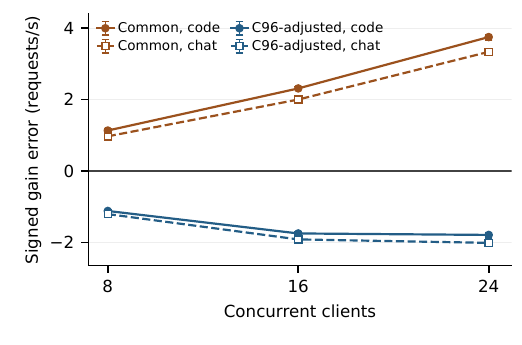}
\caption{Forecast gain minus measured gain for the original SLO. Points average three paired differences. Whiskers span their observed range. Scaling the entire ON arm by the additional C96 factor changes the sign of the error for both curves at every measured load.}
\label{fig:errors}\end{figure}

\textit{Measured choice.} All 4,608 native OFF requests and 4,606 ON requests qualified. Faster ON intake improved goodput in every pair. The smallest gains at C8, C16 and C24 were 1.53, 2.43 and 2.68 requests/s, each exceeding the one-request resolutions \(1/T\) and the larger within-arm range \(R\) (Table~\ref{tab:native}). Both curves and always-ON made the same nine choices, leaving their decision accuracy tied at these loads.

\textit{Forecast error.} For each arm, write forecast minus native goodput as
\[
 \frac{\widehat Q-Q}{T}+\widehat Q\left(\frac{1}{\widehat T}-\frac{1}{T}\right).
\]
Subtract the OFF components from the ON components to obtain the gain error. Under C96-adjusted timing, the count component averages \(-0.001\) requests/s for each curve and the duration components average \(-1.552\) (code) and \(-1.710\) (chat). The adjusted simulator models ON intake as too slow. At C24, for example, native ON intake averages 61.8 s versus 79.9--82.8 s in the forecasts, with similar qualifying counts (Table~\ref{tab:intake}). Both curves underestimate each paired gain. Common timing instead overestimates every gain, by \(+2.40\) and \(+2.10\) requests/s on average (Fig.~\ref{fig:errors}).

Across 287,653 native ON verification steps including warmup and filler, chat marginals were \((.7454,.5173,.3606)\). Their mean absolute differences from the code and chat curves were 0.40 and 3.41 percentage points. The closer code curve still gives gain errors under both timing models. This comparison tests substitution of these two published curves on one chat workload.

\begin{table}[t]
\caption{C24 rescore at 1.5 s TTFT and 20 ms TPOT. Counts sum over three blocks (1,536 requests per arm). Each request belongs to one column.}
\label{tab:failures}\centering\footnotesize
\begin{tabular}{@{}lrrrr@{}}
\toprule
Arm & Pass both & TTFT only & TPOT only & Miss both\\
\midrule
\FailureRows
\bottomrule\end{tabular}
\end{table}

At C24 and 20 ms, every miss is due to TPOT alone (Table~\ref{tab:failures}). Native ON qualifies 396, 390 and 384 of 512, gaining 6.19--6.46 requests/s over OFF. Under C96-adjusted timing, chat ties OFF in all three blocks and code-ON qualifies one, one and two. The common clock qualifies every simulated ON request at this threshold. These comparisons locate the observed mismatch at the TPOT threshold.

The one C96 calibration pair qualified 0/512 per arm at the original SLO. MTP reduced p95 TPOT from 53.06 to 47.86 ms/token and increased p95 TTFT from 1.14 to 3.22 s. At TTFT 1.5 s, rescoring at 40 and 50 ms TPOT gave native gains of \(+2.33\) and \(-2.46\) requests/s (OFF/ON hits 0/95 and 362/248). This rescore varies the objective, while curve disagreement compares forecasts at a fixed objective.

\section{Where the Two Forecasts Disagree}
\subsection{The original grid and its zero baselines}
We swept every integer concurrency from 1 to 128, with three paired blocks per load. At 45 loads we simulated OFF, both published curves and an additional curve from the C96 device run. At the other 83 loads, the OFF runs yielded zero goodput under every timing view. The 789 completed simulation windows contain 84,690 scored requests.

\begin{table}[t]
\caption{Decision coverage under the original intake-window SLO. The first two rows partition the 384 load--seed blocks. The final two rows count ties within complete comparisons.}
\label{tab:grid}\centering\footnotesize
\begin{tabular}{@{}lrrr@{}}
\toprule
 & BF16 & Common & \shortstack[r]{C96-\\adjusted}\\\midrule
OFF and both published ON curves &135&135&135\\
OFF only, zero goodput &249&249&249\\
Positive OFF blocks &0&90&90\\
Strict disagreements, positive OFF &---&0/90&0/90\\
Strict disagreements, full grid &0/384&0/384&0/384\\
Both curves tie, direct &14&11&29\\
One ON and one tie, direct &1&1&3\\\bottomrule
\end{tabular}
\end{table}

Both curves favored ON in all 90 positive-OFF blocks at C1--30 under both linear rescalings. Log interpolation gave 89 positive-OFF blocks, also all ON. Of 384 blocks, 135 included both ON runs and showed zero strict disagreements. In the other 249 blocks, zero OFF goodput precluded a strict disagreement (Table~\ref{tab:grid}). Three complete blocks had one ON choice and one tie under C96-adjusted timing. Tie status is unknown in the 249 OFF-only blocks. Raw BF16 timing yielded zero OFF goodput everywhere.

\subsection{Looser latency limits admit additional comparisons}
We rescored the archived discovery traces at every combination of TTFT limits \(\{0.5,1,1.5,2,3\}\) s and TPOT limits \(\{20,25,30,35,40,50,60\}\) ms. Event times and request order stay fixed. If \(r\) disagreements are observed and \(u\) OFF-only blocks acquire positive baseline goodput, the full-grid count is bounded by \([r,r+u]\).

\begin{table}[t]
\caption{Rescoring the discovery cohorts at TTFT 1.5 s with the C96-adjusted clock. Paired counts cover 135 complete blocks. Finish uses time through the last measured completion. Unknown blocks have positive OFF goodput and missing ON runs.}
\label{tab:slo}\centering\footnotesize
\setlength{\tabcolsep}{3.1pt}
\begin{tabular}{@{}rrrrrrrr@{}}
\toprule
&\multicolumn{2}{c}{Positive OFF}&\multicolumn{2}{c}{Strict, paired}&\multicolumn{2}{c}{Intake ties}&\\
\cmidrule(lr){2-3}\cmidrule(lr){4-5}\cmidrule(lr){6-7}
\shortstack[r]{TPOT\\ms} & All & Paired & Intake & Finish & Code & Chat & Unknown\\\midrule
\SloTableRows
\bottomrule\end{tabular}
\end{table}

At TTFT 1.5 s, relaxing TPOT to 35 and 40 ms produced four and six strict intake-window disagreements, respectively (Table~\ref{tab:slo}). All occurred in blocks whose OFF score had been zero at 30 ms. The original 90 positive-baseline blocks contributed none. At 40 ms, 21 additional directly compared blocks became eligible and another 94 had positive OFF with missing ON runs. Thus the six observed cases give a full-grid count between 6 and 100 of 384. Common timing gave zero observed cases at 40 ms in the same 135 complete blocks, with the same 94 unresolved.

All six 40-ms cases favored ON for code and OFF for chat, at C36, C40, C44 and C48. In four, every measured request qualified in every arm, so intake duration alone set the ordering. In one C48 block the OFF, code-ON and chat-ON counts were 96, 94 and 93, with goodputs of 9.84, 10.28 and 8.95 requests/s. Three of the six cleared one-request resolution on both sides. Each had at least one margin below 5\% of its better arm. One C48 block cleared both criteria at 50 and 60 ms. At 40 ms the three-seed mean margins still favored opposite settings at C36 and C48. Disagreements recurred in at most two seeds per load. C36--48 has only simulated comparisons and the hardware measurements end at C24.

\textit{Dependence on the scoring window.} As a retrospective check, we kept each qualifying-request count but changed \(T\) to the interval from the first measured dispatch through the last measured completion, with filler maintaining load. This measures how quickly a named cohort finishes. At C36--48, discovery cohorts contain only \(2C\) requests. At 30 ms the completion window gave 7/90 disagreements under C96-adjusted timing, including two 48-request C24 blocks. At 40 ms it gave six, all in different blocks from the six intake-window cases. In the 512-request holdout, both windows preserved all nine ON choices and the gain-error direction. The two sets differ in cohort length, loads and blocks, so this cross-set comparison leaves the length effect unresolved.

\subsection{A controlled change to the acceptance input}
We also multiply all three published chat marginals by \(\alpha\) at C8, C16 and C24, retaining the original SLO and intake-window definition. All arms reuse the 48-request discovery cohorts and their seeds. We supplemented the 21 uniformly spaced points from zero to one with a midpoint in each interval where any seed changed sign category under any timing view. The three-token draft and verification costs remain in place even at \(\alpha=0\).

\begin{figure}[t]\centering
\includegraphics[width=.88\columnwidth]{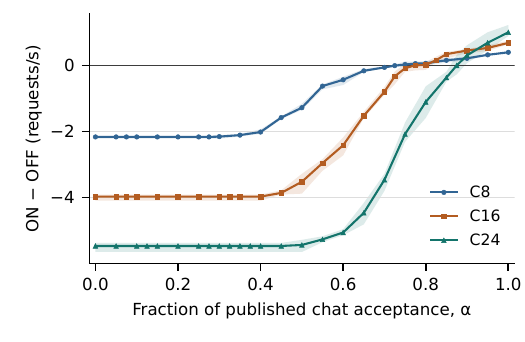}
\caption{Effect of uniformly attenuating the chat marginals under C96-adjusted timing. Points give mean intake-window goodput gains for three 48-request blocks. Shading shows their range.}
\label{fig:atten}\end{figure}

At C8, C16 and C24, unanimous ON began at sampled \(\alpha=.800\), .825 and .900, respectively, and persisted at every higher tested point (Fig.~\ref{fig:atten}). At C24 all three favored OFF at .850. At .875 one favored ON and two favored OFF. At \(\alpha=1\), chat and OFF averaged 6.47 and 5.46 requests/s. At \(\alpha=0\), forced rejection gave zero ON goodput. Under common timing, unanimous ON began much earlier, at .10, .10 and .15 respectively. These brackets describe a uniform downward perturbation at sampled points. The published code curve instead exceeds chat at all three positions.

\section{Relation to Prior Work and Scope}
EcoHash supplies the curves, OFF anchors and lower-load throughput winners~\cite{ecohash}. Prior work measures acceptance heterogeneity~\cite{specbench}, stale-table throughput loss (10.8\% for DFlash)~\cite{tabletune}, and speculative configuration ranking (43 MTP measurements in InferaSim)~\cite{inferasim}. AdaServe measures tokens from SLO-qualifying requests~\cite{adaserve}. SIRIS reports metric-dependent uncertainty in simulation recommendations~\cite{siris}. We hold draft depth and the OFF comparator fixed and assess signed gain error and forecast disagreement across scoring conditions.

The BF16 profile substitutes length-one attention for the length-four verification query. A scalar clock preserves this approximation. The 8,192 batch-token limit also exceeds the profile acquisition cap of 2,048. At twelve other published loads, C96-adjusted ON p95 TPOT had about 29\% median absolute percentage error. The native comparison uses one chat prompt pool and GPU type. The relative timing adjustment rests on one C96 pair, and the three lower loads test transfer from that anchor.

\section{Conclusion}
At C8, C16 and C24, both curves and always-ON matched all nine native winners. The C96 adjustment understated gain through longer simulated ON intake, while common timing overstated it. Simulated intake and completion windows gave zero and seven strict disagreements at 30 ms and six each in disjoint blocks at 40 ms. Report signed gain error, scoring window, and eligible comparison counts.

\section*{Acknowledgment}
OpenAI Codex assisted with drafting and revision throughout the manuscript and generated study-specific collection, analysis and plotting code.
\newcommand{\reftitle}[2]{\href{#1}{\textquotedblleft#2\textquotedblright}}

\end{document}